\documentclass[conference]{IEEEtran}
\IEEEoverridecommandlockouts
\usepackage{cite}
\usepackage{amsmath,amssymb,amsfonts}
\usepackage{algorithmic}
\usepackage{graphicx}
\usepackage{textcomp}
\usepackage{xcolor}
\usepackage{multirow}
\usepackage{array}
\usepackage{subcaption}
\usepackage{tabularx}
\usepackage{float}
\usepackage{comment}
\usepackage{microtype}
\newcommand{\Description}[1]{}

\def\BibTeX{{\rm B\kern-.05em{\sc i\kern-.025em b}\kern-.08em
    T\kern-.1667em\lower.7ex\hbox{E}\kern-.125emX}}

\usepackage{color} 
\usepackage{soul}
\usepackage[normalem]{ulem}
\usepackage{url}
\begin{document}

\title{ANDROVEIL: A Reproducible Dataset of Obfuscated Android Malware%
\thanks{This is the author's accepted manuscript
for the 23rd International Conference on Privacy,
Security, and Trust (PST 2026), Ottawa, Canada,
August 26--28, 2026.}%
\thanks{\copyright~2026 IEEE.
Personal use of this material is permitted.
}}

\author{\IEEEauthorblockN{Annan Fu}
\IEEEauthorblockA{\textit{Khoury College of Computer Sciences} \\
\textit{Northeastern University}\\
Vancouver, Canada \\
fu.anna@northeastern.edu}
\and
\IEEEauthorblockN{Weijian Zhao}
\IEEEauthorblockA{\textit{Khoury College of Computer Sciences} \\
\textit{Northeastern University}\\
Vancouver, Canada \\
zhao.weij@northeastern.edu}
\and
\IEEEauthorblockN{Jiani Guo}
\IEEEauthorblockA{\textit{Khoury College of Computer Sciences} \\
\textit{Northeastern University}\\
Vancouver, Canada \\
guo.jiani1@northeastern.edu}
\and
\IEEEauthorblockN{Xinyu Zeng}
\IEEEauthorblockA{\textit{Khoury College of Computer Sciences} \\
\textit{Northeastern University}\\
Vancouver, Canada\\
zeng.xinyu@northeastern.edu}
\and
\IEEEauthorblockN{Maryam Tanha}
\IEEEauthorblockA{\textit{Khoury College of Computer Sciences} \\
\textit{Northeastern University}\\
Vancouver, Canada \\
m.tanha@northeastern.edu}

}

\maketitle

\begin{abstract}
The rapid evolution of obfuscation techniques in Android malware presents a significant challenge to existing detection mechanisms. Research in this domain is further hindered by the lack of recent, well-labeled, and reproducible datasets that explicitly capture obfuscation-related metadata. To address this gap, this paper presents ANDROVEIL, a reproducible and time-stamped dataset of 9,891 Android malware samples spanning 2021 to 2025. ANDROVEIL is constructed through a dual-pipeline methodology: a controlled obfuscation generation pipeline that applies Obfuscapk transformations to originally non-obfuscated malware samples, and an obfuscation verification pipeline that analyzes originally obfuscated samples using rule-based evidence extracted from Mobile Security Framework (MobSF), APKiD, and VirusTotal reports. Furthermore, all retained APKs undergo automated functional verification using the Android Monkey tool to ensure that they are installable and executable. Furthermore, all the apps in the dataset undergo automated functional verification via the Android Monkey tool to ensure they are successfully installable and executable.  This work provides the research community with a recent, reproducible dataset and metadata generation pipeline for studying obfuscation-resistant Android malware detection.
\end{abstract}

\begin{IEEEkeywords}
Android malware, Obfuscation, Dataset, Mobile security
\end{IEEEkeywords}

\section{Introduction}
With the widespread adoption of mobile devices, Android has become the dominant mobile operating system worldwide, making it a prime target for cyber attackers. In recent years, obfuscated malware has evolved rapidly, employing increasingly sophisticated mechanisms to bypass detection and compromise systems~\cite{chandran2025static}. Adversaries frequently use code obfuscation techniques such as identifier renaming, string encryption, reflection, and packing that conceal malicious intent while preserving functionality~\cite{dong2018understanding}~\cite{guo2022survey}. Obfuscation is also widely adopted by benign developers to protect intellectual property, blurring the line between legitimate and malicious applications and complicating the task of malware detection.

Chandran et al.~\cite{chandran2025static} provide a comparative synthesis of detection paradigms encompassing static, dynamic, hybrid, and AI-based approaches, highlighting the trade-offs each faces when confronting advanced obfuscation techniques. As obfuscation techniques continue to evolve, researchers across all detection paradigms have sought to improve robustness against increasingly sophisticated code obfuscation. However, a major challenge underlying this effort is the availability of comprehensive, well-labeled, and reproducible malware datasets that capture diverse obfuscation techniques. Existing datasets such as Drebin~\cite{arp2014drebin}, AMD~\cite{wei2017deep}, and Genome~\cite{zhou2012dissecting} have supported progress in malware detection and family classification. Nevertheless, Monika et al.~\cite{monika2023analysing} conducted a systematic review of mobile malware datasets and revealed widespread issues of aging, duplication, and inconsistent labeling, with over 20\% of datasets no longer publicly available. Such inconsistencies limit reproducibility and hinder fair comparison across studies. More importantly, most existing datasets fail to include obfuscated samples or evaluate how obfuscation impacts feature extraction and detection performance. This gap underscores the need for up-to-date and reproducible datasets that explicitly incorporate obfuscation diversity to better reflect real-world Android threats. Kumar et al.~\cite{kumar2022androobfs} partially addressed this limitation by introducing AndroOBFS, a time-tagged obfuscated malware dataset containing 16,279 malware samples across six obfuscation categories with malware family information. While valuable, AndroOBFS has several notable limitations: it relies on Dex file modification timestamps, which can be manipulated, and covers samples only through 2020 with limited representation from that year. Additionally, post-obfuscation functionality was not validated through sample execution; the authors acknowledge as a limitation that some obfuscated apps may crash and that execution-status information is not available.

Based on the motivation and research gap discussed above, our research is guided by the following two core questions:
\begin{enumerate}
    \item \textbf{RQ1:} How can we construct a reproducible obfuscated Android malware dataset with reliable timestamps, obfuscation labels, and malware family labels?
  \item \textbf{RQ2:} Which methods can be utilized to cross-validate obfuscation in obfuscated malware samples?
\end{enumerate}

To address the above research questions, this paper introduces ANDROVEIL, a reproducible dataset of Android malware spanning 2021 to 2025. ANDROVEIL is built through two complementary pipelines. The first pipeline applies controlled transformations (using Obfuscapk~\cite{aonzo2020obfuscapk}\cite{obfuscapk}) to originally non-obfuscated malware samples, producing reproducible technique-level labels for robustness benchmarking. The second pipeline analyzes originally obfuscated malware samples using rule-based evidence from MobSF static analysis reports, APKiD signatures, and VirusTotal sandbox behavior reports. These two subsets serve different purposes: the generated subset provides controlled and reproducible obfuscation transformations, while the originally obfuscated subset captures in-the-wild obfuscation evidence observed from public malware-analysis platforms.

To verify that the retained samples are usable for downstream research, we executed APKs and simulated user interactions using Android Monkey~\cite{monkey} on both emulators and a physical device. This functional verification step filters out samples that cannot be successfully installed or executed. The resulting dataset supports controlled obfuscation-resilience benchmarking, real-world obfuscation analysis, malware family studies, and reproducible metadata generation. The dataset and code are publicly available\footnote{Dataset and code repository: \url{https://github.com/maryam-tanha/ObfuscatedAndroidMalware}, archived under DOI: \url{https://doi.org/10.5281/zenodo.20726647}.} to facilitate future research and ensure reproducibility.

\section{Related Work}

\begin{table}[t]
\caption{Obfuscapk obfuscation techniques taxonomy and specific obfuscators~\cite{aonzo2020obfuscapk}.}
\label{tab:obfuscapk_taxonomy}
\centering
\footnotesize

\begin{tabularx}{\columnwidth}{|p{0.23\columnwidth}|p{0.25\columnwidth}|X|}
\hline
\textbf{Category} & \textbf{Obfuscator} & \textbf{Description} \\
\hline\hline
\multirow{3}{*}{\textbf{Trivial (3)}} 
& NewAlignment & Realign the application \\
\cline{2-3}
& NewSignature & Re-sign the application with a new custom signature \\
\cline{2-3}
& Rebuild & Rebuild the application \\
\hline
\multirow{3}{*}{\textbf{Rename (3)}} 
& ClassRename & Change the package name and rename classes (also in the manifest) \\
\cline{2-3}
& FieldRename & Rename fields \\
\cline{2-3}
& MethodRename & Rename methods \\
\hline
\multirow{4}{*}{\textbf{Encryption (4)}} 
& AssetEncryption & Encrypt asset files \\
\cline{2-3}
& ConstStringEncryption & Encrypt constant strings in code \\
\cline{2-3}
& LibEncryption & Encrypt native libs \\
\cline{2-3}
& ResStringEncryption & Encrypt strings in resources (only those called inside code) \\
\hline
\multirow{9}{*}{\textbf{Code (9)}} 
& AdvancedReflection & Invoke dangerous Android framework APIs via reflection \\
\cline{2-3}
& ArithmeticBranch & Insert junk arithmetic computations and a never-taken branch \\
\cline{2-3}
& CallIndirection & Wrap calls through new intermediate methods (call indirection) \\
\cline{2-3}
& DebugRemoval & Remove debug information \\
\cline{2-3}
& Goto & Insert goto instructions to alter the control-flow graph \\
\cline{2-3}
& MethodOverload & Create overloaded void methods with extra args and junk body \\
\cline{2-3}
& Nop & Insert random nop instructions within methods \\
\cline{2-3}
& Reflection & Redirect suitable method invocations to reflection-based calls \\
\cline{2-3}
& Reorder & Reorder basic blocks, invert conditions, and rearrange via gotos \\
\hline
\multirow{1}{*}{\textbf{Resources (1)}} 
& RandomManifest & Randomly reorder entries in the manifest file \\ 
\hline
\end{tabularx}
\end{table}
Dong et al.~\cite{dong2018understanding} conducted one of the first large-scale investigations of obfuscation in the wild, revealing mainstream Android obfuscation techniques such as renaming, string encryption, reflection, and packing. Guo et al.~\cite{guo2022survey} provided a systematic taxonomy that organizes obfuscation techniques into five main categories: data obfuscation, layout obfuscation, control flow obfuscation, code feature-based obfuscation, and runtime-based obfuscation. Chandran et al.~\cite{chandran2025static} highlighted how obfuscation continues to undermine static and dynamic detection, even in the era of AI-driven methods. These studies confirm that obfuscation is pervasive, diverse, and constantly evolving. 

AAMO \cite{preda2017testing} provided the first comprehensive framework for systematically evaluating Android antivirus tools against various obfuscation methods using the Android Malware Genome Project dataset. However, their repository has not been maintained in recent years, highlighting the need for sustained dataset maintenance efforts. 

Multiple studies augment the original Drebin dataset with synthetically obfuscated variants for anti-obfuscation research. DANdroid \cite{millar2020dandroid} uses DexProtector \cite{dexprotector} to generate 68,880 samples with binary obfuscation labels across four techniques, while MGOPDroid \cite{tang2022android} applies AVPASS \cite{avclass} to create 66,541 obfuscated samples using seven different techniques. However, widespread reliance on decade-old malware samples creates a temporal gap that fails to reflect current threat landscapes.

You et al.~\cite{you2021comparative} compared optimization, obfuscation, and deobfuscation tools such as R8 \cite{r8}, Obfuscapk, ReDex \cite{redex}, and DeGuard \cite{deguard}. The study concludes that no single tool covers all three roles. R8 covers optimization and obfuscation from source, ReDex adds bytecode-level optimization post-compilation, and DeGuard handles deobfuscation of renamed symbols — highlighting that a complete Android security workflow requires combining tools from all three categories. Recent studies have used Obfuscapk~\cite{obfuscapk}\cite{aonzo2020obfuscapk} to generate obfuscated Android apps. Obfuscapk serves as an open-source tool that obfuscates compiled Android apps without source code by applying techniques to decompiled smali code, resources, and manifest. The obfuscators provided by Obfuscapk are classified into five categories (Table~\ref{tab:obfuscapk_taxonomy}). 

Sharma et al.~\cite{sharma2025mosdroid} introduced MOSDroid, which integrates malware from Drebin and benign apps from AndroZoo~\cite{Allix:2016:ACM:2901739.2903508}, applying Obfuscapk obfuscation tool to generate nearly 26K obfuscated APKs. While offering a large-scale coverage, its design is narrowly focused on validating opcode-based ML detection, which constrains its applicability as a general-purpose dataset.

Kumar et al.~\cite{kumar2022androobfs} released AndroOBFS, which contained 16,279 malware samples obfuscated with six obfuscation types and family labels. AndroOBFS has two critical limitations for long-term benchmarking. First, its time-tagging relies on Dex file modification dates, which can be manipulated and thus weaken the reliability of its apps's timestamps. Second, the dataset only spans up to 2020, with relatively few samples from that year due to collection constraints, making it less representative of recent malware and obfuscation practices. Third, the authors did not validate post-obfuscation executability and mentioned that some obfuscated apps may crash, with no execution-status metadata provided. 
\begin{figure*}[t]
  \centering
  \includegraphics[width=\textwidth]{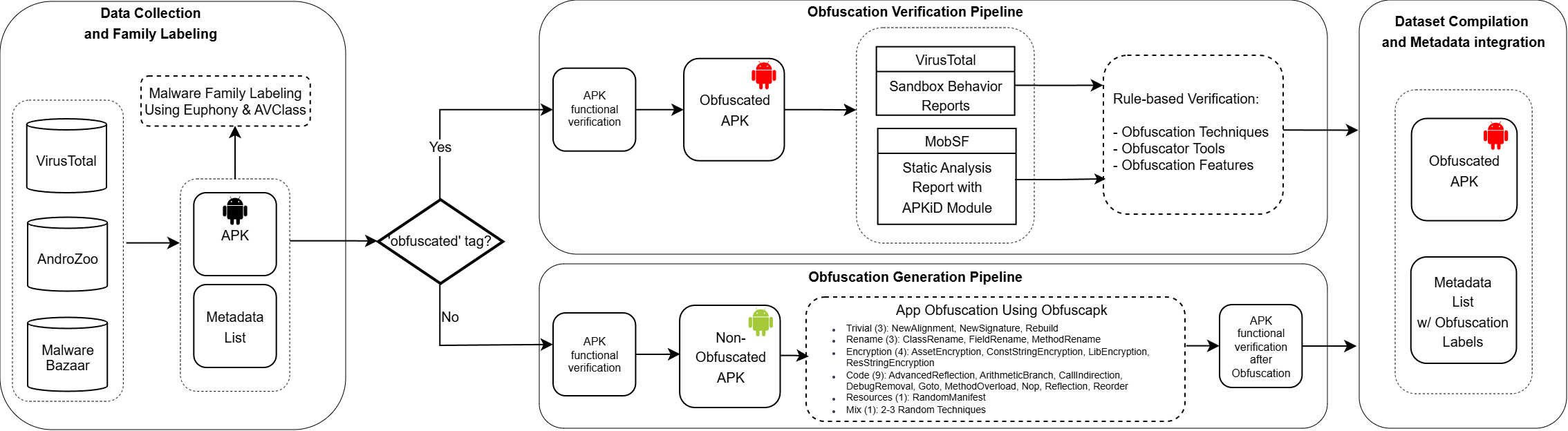}
  \caption{Overview of Our Methodology}
  \label{fig:pipeline}
\end{figure*}
\section{Dataset Design and Methodology}
\subsection{Overview}
Our methodology adopts a dual-pipeline framework based on the original obfuscation status of the collected samples, as shown in Fig.~\ref{fig:pipeline}. The goal is to build a reproducible dataset of obfuscated Android malware, named ANDROVEIL, while explicitly preserving the provenance of each sample. The first pipeline extends the AndroOBFS framework and systematically applies category-specific obfuscation techniques using Obfuscapk to malware samples that were originally non-obfuscated. This generated subset is intended to provide controlled, reproducible, and technique-labeled transformations for robustness benchmarking. The second pipeline focuses on malware samples already tagged as \texttt{obfuscated} in VirusTotal~\cite{virustotal}. For these originally obfuscated samples, we implement a rule-based verification process that analyzes sandbox behavior reports from VirusTotal and static analysis reports from MobSF (Mobile Security Framework)~\cite{mobsf}. This process identifies obfuscation-related evidence, including specific technique indicators, detected obfuscator tools, and behavioral patterns observed in applications.

The two pipelines are complementary rather than interchangeable. The generated subset provides stronger control over applied transformations, whereas the originally obfuscated subset provides stronger ecological validity by reflecting obfuscation evidence observed in the wild. ANDROVEIL therefore supports multiple evaluation settings, including controlled synthetic robustness testing, in-the-wild obfuscation analysis, and combined training or benchmarking studies.

\subsection{Dataset Creation Pipeline}

\subsubsection{\textbf{Data Collection and Family Labeling}}
Our dataset initially acquired malware samples from two primary repositories - AndroZoo and MalwareBazaar~\cite{bazaarabusech2025} spanning 2021 to 2025, identified by SHA256 hashes. The verification approach presented in~\cite{tanha2026selfsupervised} showed that both \texttt{uploadDate} and \texttt{first\_submission\_date} can serve as reliable proxy timestamps for approximating an app’s market release date. Therefore, the timestamps assigned to samples in our dataset are derived primarily from AndroZoo’s \texttt{uploadDate} metadata and VirusTotal’s \texttt{first\_submission\_date}. For AndroZoo samples, we applied \texttt{vt\_detection} $\geq$ 10 following the AndroOBFS methodology to filter samples flagged as malware by at least 10 antivirus engines, with a temporal scope spanning 2021 to 2025. To address the scarcity of recent malware in AndroZoo, we supplemented our dataset with samples from MalwareBazaar. Although all samples from MalwareBazaar are malware by default, data quality was further verified using VirusTotal: any samples flagged by zero antivirus engines were excluded. Additionally, we applied the same temporal classification approach using the available timestamp metadata.

We collected raw APK files alongside a comprehensive metadata list including SHA256 hashes, package and version code identifiers, AV engine detection counts, timestamps, and VirusTotal's obfuscation indicators (mainly the \texttt{obfuscated} tag). We leveraged Euphony~\cite{euphony} and AVClass~\cite{avclass} to label malware families. For each sample, we recorded the following information:
\begin{enumerate}
    \item \textbf{Euphony type}: This is obtained by tokenizing VirusTotal vendor labels and mapping tokens to Euphony’s high-level categories (e.g., trojan, adware);
    \item \textbf{Euphony family}: It is selected as the most strongly supported vendor token (absent when evidence is insufficient);
    \item \textbf{AVClass family}: This is produced through taxonomy-based normalization and cross-vendor consensus (when no consensus is reached, it is reported as \texttt{SINGLETON}).
\end{enumerate}
Since Euphony type provides the most reliable summarization of family categories, we adopted it as the primary labeling reference and excluded samples without this label. This ensures that every retained sample has at least one high-level family type, while still preserving Euphony family and AVClass labels for completeness. After applying family labeling using both Euphony and AVClass and excluding samples without Euphony type labels, our initial dataset encompasses 13,734 unique Android malware samples. Based on the \texttt{obfuscated} tag extracted from VirusTotal's metadata, 4,083 samples (30\%) were identified as originally obfuscated and 9,651 samples (70\%) as non-obfuscated.

\subsubsection{\textbf{Functional Verification}}

After collecting 4,083 originally obfuscated APKs and 9,651 originally non-obfuscated APKs, we performed a functional integrity verification step before constructing the final dataset. The purpose of this step was to ensure that all retained APKs could still be successfully installed and executed, so that the dataset would not include structurally broken or non-runnable applications. To achieve this, we conducted dynamic testing using Android emulators and a physical Pixel 6 device (Android 13, API level 33). 

As an initial step in functional verification, we conducted preprocessing to extract APK metadata, including package identifiers, target SDK version, minimum SDK version, and installation constraints. Based on these metadata, samples were assigned to different execution environments, as some APKs could be reliably executed on specific emulators while others were incompatible because of SDK-version or runtime constraints. Samples that exhibited emulator-specific issues or required closer-to-real-device behavior were further validated on a physical Pixel 6 device. For each successfully installed sample, we then executed a Monkey-based dynamic test to simulate user interaction events and verify whether the application could launch and remain functionally responsive during automated interaction. 

This verification process served as a quality control stage for both groups of APKs: originally obfuscated samples and non-obfuscated samples selected for subsequent obfuscation. Across the 13,734 samples collected after family labeling, we identified 3,151 samples that failed functional verification and could not be executed successfully. Since these APKs could not pass functional verification, we excluded them from the final runnable corpus. After this filtering step, 10,583 samples (3,186 originally obfuscated and 7,524 non-obfuscated) remained and were retained for subsequent analysis.

\subsubsection{\textbf{Obfuscation Generation Pipeline for Non-obfuscated Samples}}
Building upon the AndroOBFS framework, we systematically applied obfuscation to originally non-obfuscated samples (those lacking the
\texttt{obfuscated} indicator in VirusTotal) using Obfuscapk version 1.3.0. Our framework processes samples quarter-by-quarter for each year across 18 obfuscators, including 17 real obfuscators distributed in four main categories (\emph{Rename}, \emph{Encryption}, \emph{Code}, \emph{Resources}) as shown in Table~\ref{tab:obfuscapk_taxonomy}, and a \emph{Mix} obfuscator combining 2–3 randomly selected techniques. Every sample undergoes three mandatory build steps in \emph{Trivial} category (Rebuild, NewAlignment, NewSignature) to produce valid APKs. This temporal distribution control ensures balanced technique coverage across time periods.

Different techniques provided by Obfuscapk have different success rates, with some failing frequently due to complexity and incompatibilities across applications. To maximize successful obfuscations while maintaining balanced technique representation, we designed a three-stage pipeline. First, we pre-screened all samples using a simple rebuild test to identify which applications can be successfully obfuscated. Second, we calculated target quotas for each of the 18 obfuscators based on the total number of obfuscatable samples, ensuring even distribution across all obfuscation types. Third, we processed samples using a priority-based approach: applying challenging techniques with higher failure rates first, then automatically falling back to more reliable techniques when primary attempts fail, thereby maximizing both technique coverage and overall success rates. 

As we mentioned earlier, from the original set of 9,651 non-obfuscated samples, we first applied functional verification to ensure that only runnable APKs were retained for subsequent obfuscation. After this filtering step, 7,524 APKs were confirmed to execute successfully. These functionally verified APKs were then processed through the obfuscation generation pipeline. Among them, 692 APKs failed during the obfuscation generation stage, while 6,832 APKs were successfully transformed into obfuscated versions. We then conducted a post-functional verification stage on these 6,832 obfuscated APKs to ensure that the obfuscation process had not compromised their functional integrity. In this stage, 127 APKs failed the Monkey-based execution test, and the remaining 6,705 APKs were retained as the final successfully obfuscated and functionally verified apps. After processing this pipeline, the metadata list was updated to include detailed obfuscation results, including the obfuscation techniques and applied obfuscation types.

\subsubsection{\textbf{Obfuscation Verification Pipeline for already Obfuscated Samples}}
All originally obfuscated samples were processed through our rule-based obfuscation verification pipeline, which relies on data collected from two primary sources:
\begin{enumerate}
    \item \textbf{MobSF static analysis reports}, which include APKiD~\cite{apkid} module outputs for signature-based identification of obfuscator tools; and
    \item \textbf{VirusTotal sandbox behavior reports}, which provide behavior tags, execution traces, and runtime indicators related to static and dynamic obfuscation behaviors.
\end{enumerate}

To maintain consistency with our dataset's obfuscation generation pipeline, we adopted the Obfuscapk framework to define the obfuscation technique taxonomy used for verification. Since neither MobSF nor VirusTotal reports provide direct identification of obfuscation techniques, we developed rule-based detection algorithms that analyze collected reports using custom pattern-matching and signature-based rules mapped to Obfuscapk technique categories. Our detection framework covers identification of obfuscation techniques, detection of code obfuscation tools, and extraction of behavioral patterns.

The rules and mapping logic were based on three key aspects:
\begin{enumerate}
    \item Empirical pattern analysis by comparing MobSF reports and VirusTotal reports before and after applying Obfuscapk techniques to a baseline non-obfuscated application;
    \item Systematic mapping of APKiD signatures to Obfuscapk technique categories through pattern matching against APKiD descriptions embedded in MobSF reports; and
    \item Dataset-wide analysis to identify recurring behavioral patterns correlated with VirusTotal’s \texttt{obfuscated} tags as triggered by specific sandbox reports.
\end{enumerate}

MobSF-based detection consists of two parts:
\begin{enumerate}
    \item \textit{Obfuscation technique detection} — applying our defined pattern-matching rules to identify up to eight obfuscation techniques through static report analysis, mapping detected patterns to Obfuscapk obfuscators such as ClassRename, FieldRename, MethodRename, ConstStringEncryption, ArithmeticBranch, Goto/Reorder, and Nop;
    \item \textit{Obfuscator tool identification} — matching all obfuscator tools detected by APKiD rules across different file types, including DEX files, native libraries, resources, and DLL files.
\end{enumerate}

\textbf{VirusTotal-based detection}
includes two parts:
\begin{enumerate}
    \item \textit{Obfuscation technique detection} — applying behavioral pattern analysis rules to infer three obfuscation techniques, mapping detected behavioral signatures to Obfuscapk techniques such as MethodRename and Goto/Reorder;
    \item \textit{Behavioral pattern extraction} — identifying meaningful behavioral patterns correlated with VirusTotal’s \texttt{obfuscated} tag, including detection of \textit{MITRE ATT\&CK technique T1406 (“Obfuscates method names”)} from sandbox reports and the presence of base64 encoding algorithms observed in VirusTotal R2DBox behavioral traces.
\end{enumerate}

After processing this pipeline, the metadata list was updated to include detailed information, including sandbox names, obfuscator tools identified, obfuscation techniques detected in both reports, and other behavioral patterns observed.

\section{Dataset Analysis and Evaluation}

Table~\ref{tab:data_distribution_final} presents the final distribution of our Android malware dataset after applying our dual-pipeline methodology. The dataset contains 9,891 malware samples sourced from AndroZoo and MalwareBazaar, spanning 2021 to 2025. Among these samples, 6,705 were successfully transformed and functionally verified through the Obfuscapk-based generation pipeline, while 3,186 were originally obfuscated samples analyzed through the rule-based verification pipeline.

\begin{table}[t]
\caption{Final year-wise statistics of our filtered dataset after functional verification.}
\centering
\resizebox{\columnwidth}{!}{%
\begin{tabular}{|c|c|c|c|c|c|}
\hline
\multirow{3}{*}{\textbf{Year}} &
\multicolumn{2}{c|}{\textbf{Source}} &
\multicolumn{2}{c|}{\textbf{Obfuscation Status}} &
\multirow{3}{*}{\textbf{Total}} \\
\cline{2-5}
& \textbf{AndroZoo} & \textbf{MalwareBazaar} &
\textbf{Originally} & \textbf{Successfully Obfuscated} & \\
& & & \textbf{Obfuscated} & \textbf{by Obfuscapk} & \\
\hline
2025 & 5 & 416 & 323 & 98 & 421 \\
2024 & 91 & 710 & 653 & 148 & 801 \\
2023 & 430 & 845 & 1,031 & 244 & 1,275 \\
2022 & 1,811 & 508 & 402 & 1,917 & 2,319 \\
2021 & 5,039 & 36 & 777 & 4,298 & 5,075 \\
\textbf{Total} & \textbf{7,376} & \textbf{2,515} & \textbf{3,186} & \textbf{6,705} & \textbf{9,891} \\
\hline
\end{tabular}%
}
\label{tab:data_distribution_final}
\end{table}

\subsection{Family Distribution}
To evaluate the diversity of the collected malware samples, we analyzed their family labels derived from our dataset creation pipeline. Specifically, we focus on the high-level categories provided by Euphony, as they offer the most standardized representation of the dataset's threat landscape.

\subsubsection{\textbf{Distribution of Top Euphony Types: }}
\begin{figure}[t]
  \centering
  \includegraphics[width=1.0\columnwidth]{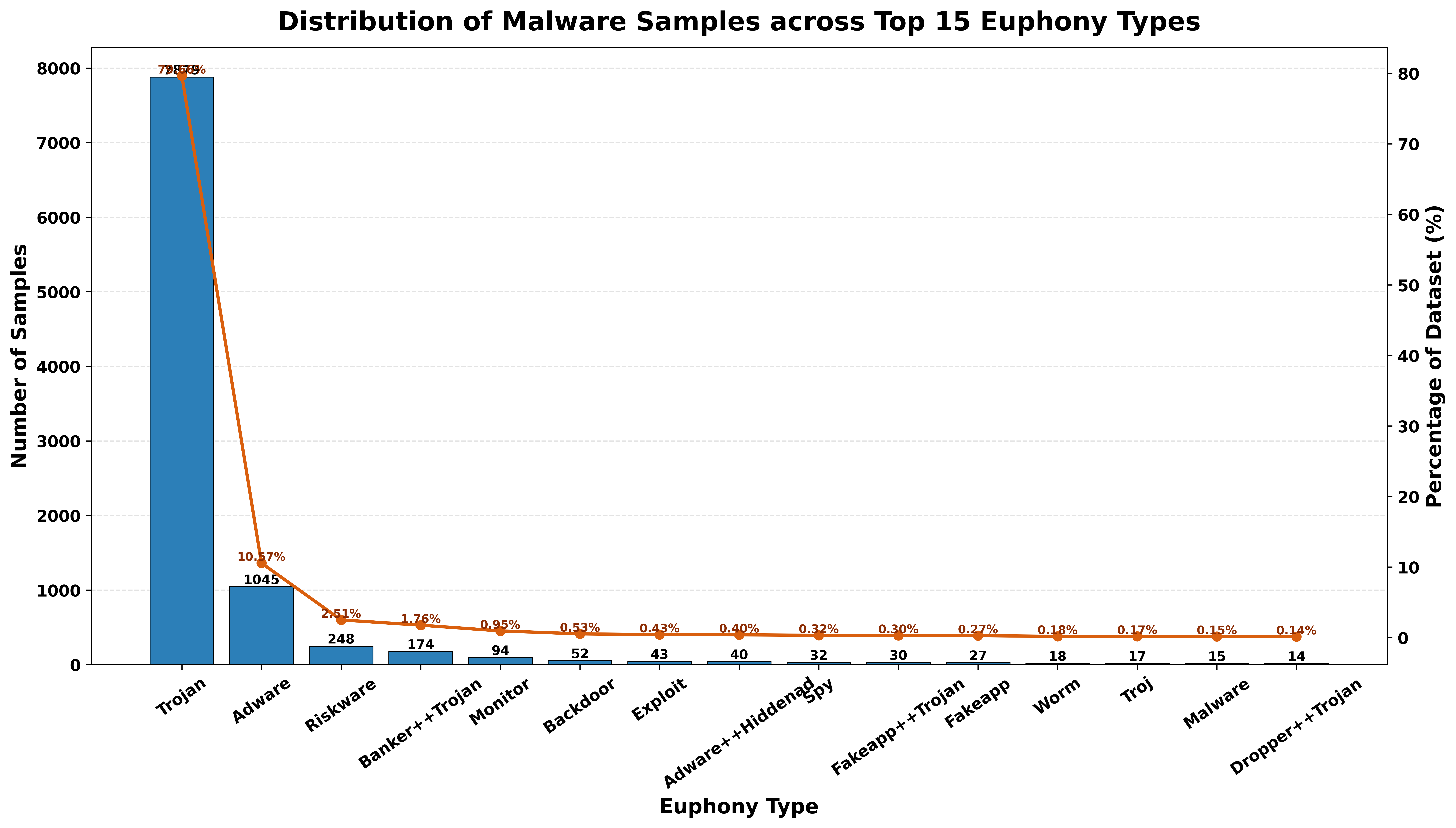}
  \caption{Dist. of Malware Samples across Top 15 Euphony Types}
  \label{fig:top_15_euphony_types}
  \Description{Bar chart showing the distribution of malware samples among the top 15 Euphony malware types.}
\end{figure}

The analysis of malware family distribution based on Euphony-normalized type labels, as illustrated in Fig.~\ref{fig:top_15_euphony_types}, indicates that the filtered dataset remains heavily dominated by Trojan samples, which account for approximately 79.66\% of all instances, followed by Adware at 10.57\% and Riskware at 2.51\%, while all remaining Euphony types individually contribute to less than 2\% of the corpus. The high representation of Trojans in our dataset is consistent with both industry threat reports and prior academic studies, which identify Trojans as one of the most prevalent categories of Android/mobile malware~\cite{kaspersky}\cite{sharma2025characterization}.

\subsubsection{\textbf{Cardinality of Euphony Types per APK: }} We further investigated the complexity of label assignments to understand whether applications typically exhibit multiple malicious behaviors simultaneously. The vast majority of samples are mono-typed: 95.35\% of the applications are tagged with a single Euphony type. Only a small fraction, 4.36\%, are assigned two types, and an almost negligible portion (0.29\%) exhibit three types. This suggests that in our filtered dataset, most malicious applications are specialized, primarily exhibiting characteristics of a single specific threat category rather than a blend of multiple malicious behaviors.

\begin{figure*}[t]
  \centering
  \includegraphics[width=1.8\columnwidth]{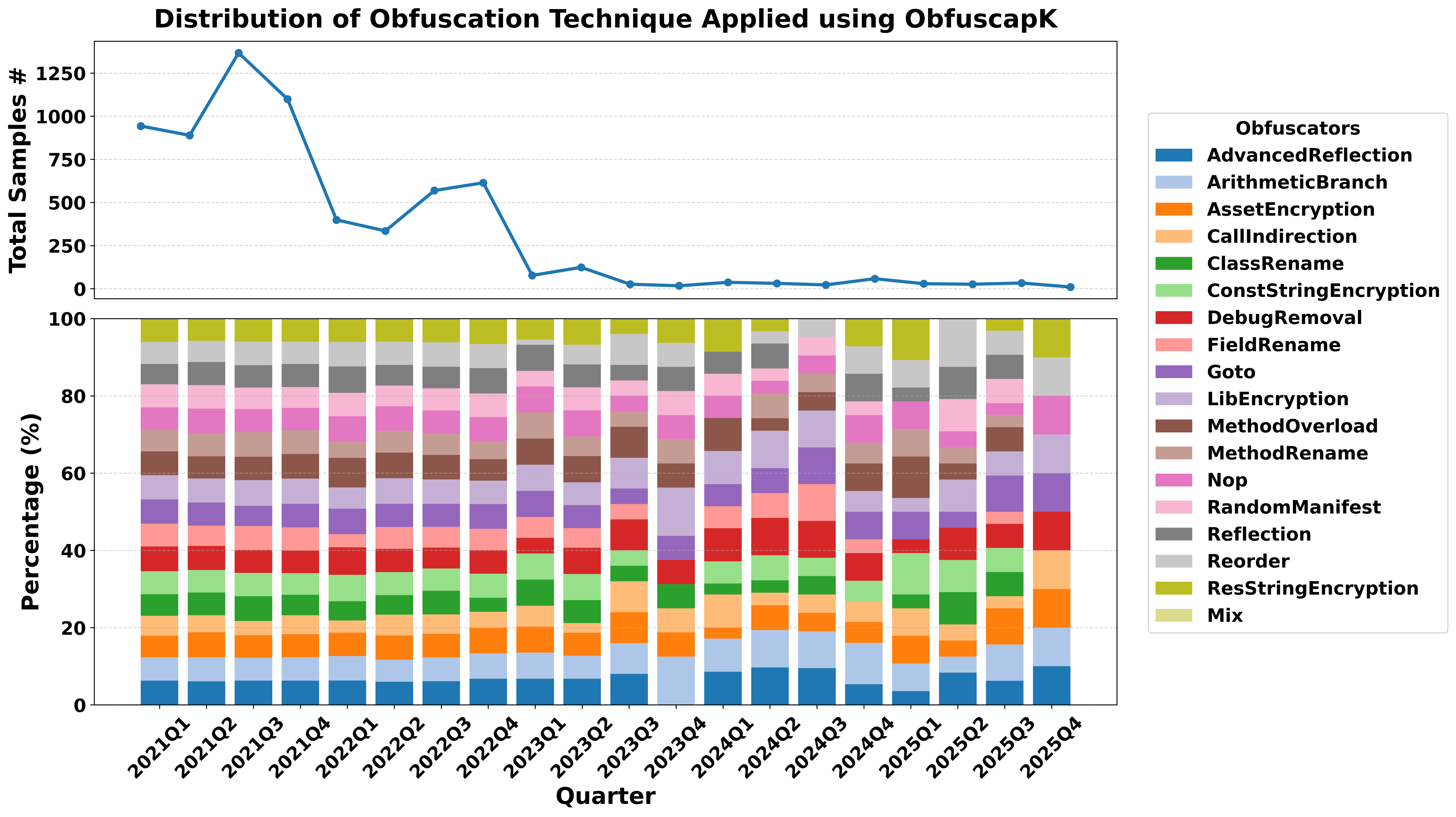}
  \caption{Distribution of Obfuscation Technique Applied using Obfuscapk}
  \label{fig:obfuscation_distribution}
  \Description{Composite chart showing the number of samples obfuscated in each quarter (line plot), and the percentage distribution of Obfuscapk obfuscation techniques across quarters (stacked bar chart), including both single-technique and mixed-technique samples.}
  
\end{figure*}
\subsection{Obfuscation Pipeline} 
 The obfuscation technique distribution shown in Fig.~\ref{fig:obfuscation_distribution} is therefore based on the 6,705 successfully obfuscated and functionally verified APKs. All samples underwent three mandatory Trivial obfuscation steps (Rebuild, NewAlignment, NewSignature) to produce valid APKs, which are not reflected in the distribution analysis.
The temporal distribution shows higher sample counts in earlier periods (2021--2022), followed by a gradual decline toward recent quarters (2023--2025), which reflects two challenges in our data collection and processing pipeline. First, AndroZoo experienced a substantial reduction in recent samples satisfying our \texttt{vt\_detection} $\geq$ 10 criterion. Second, although MalwareBazaar served as a complementary source with stronger recent sample availability, it exhibited substantially lower obfuscation robustness than AndroZoo. Across the original 9,651 non-obfuscated samples, the overall obfuscation failure rate was 49.33\% for MalwareBazaar, compared with 9.87\% for AndroZoo. This disparity suggests that recent malware samples from MalwareBazaar more frequently contain structural and packaging characteristics that lead to incompatibilities during the obfuscation process, causing some transformed applications to become unparsable or fail during rebuilding. Despite the smaller number of successfully retained samples in recent years, balanced quarterly coverage was maintained, ensuring consistent technique representation across the five-year span. Our rule-based verification pipeline was applied to 4,083 originally obfuscated samples. The obfuscation in these samples were verified through complementary analysis of MobSF static analysis reports and VirusTotal sandbox behavior reports in terms of obfuscation techniques, obfuscator tools, and other behavioral patterns observed from particular sandbox reports.

\subsubsection{\textbf{Obfuscation Technique Detection}} As shown in Fig.~\ref{fig:obfuscation_technique_detected}, our detection pipeline identified 8 distinct obfuscation techniques with a combined total of 5,117 detections across both detection sources. \textit{MethodRename} emerged as the most prevalent technique with 3,021 detections (2,703 from VirusTotal reports, 318 from MobSF reports), followed by \textit{Goto} and \textit{Reorder} techniques (643 detections each from both sources). MobSF's static analysis was useful in detecting renaming-based techniques, identifying 394 \textit{ClassRename}, 348 \textit{FieldRename} and 318 \textit{MethodRename} instances, while VirusTotal's dynamic analysis was more effective for behavioral obfuscation patterns including \textit{Goto} and Reorder.

\subsubsection{\textbf{Obfuscator Tool Identification}} APKiD signatures embedded within MobSF reports enabled identification of 12 distinct obfuscator tools (shown in Fig.~\ref{fig:obfuscation_tool_detected}) across 829 samples. Obfuscator-LLVM \cite{ieeespro2015-JunodRWM} dominated the landscape with 530 detections (63.9\% of tool-specific identifications), indicating widespread adoption of LLVM-based obfuscation in real-world malware. Commercial and custom tools showed significant diversity, including Alipay\footnote{Alipay and ByteGuard appear to be proprietary internal obfuscation solutions; thus, no public documentation or academic literature is available for citation.\label{fn:proprietary}} (139 samples, 16.8\%), BlackObfuscator \cite{blackobfuscator2025} (48 samples, 5.8\%), and ByteGuard\textsuperscript{\ref{fn:proprietary}} (43 samples, 5.2\%). The presence of commercial tools like DexGuard \cite{dexguard} (14 samples) and Arxan \cite{arxan2025} (9 samples) suggests sophisticated threat actors employ professional-grade obfuscation solutions.

\subsubsection{\textbf{Sandbox Detection Observations} }
\begin{figure}[t]
    \centering

    \begin{subfigure}[t]{0.95\linewidth}
        \centering
        \includegraphics[width=\linewidth]{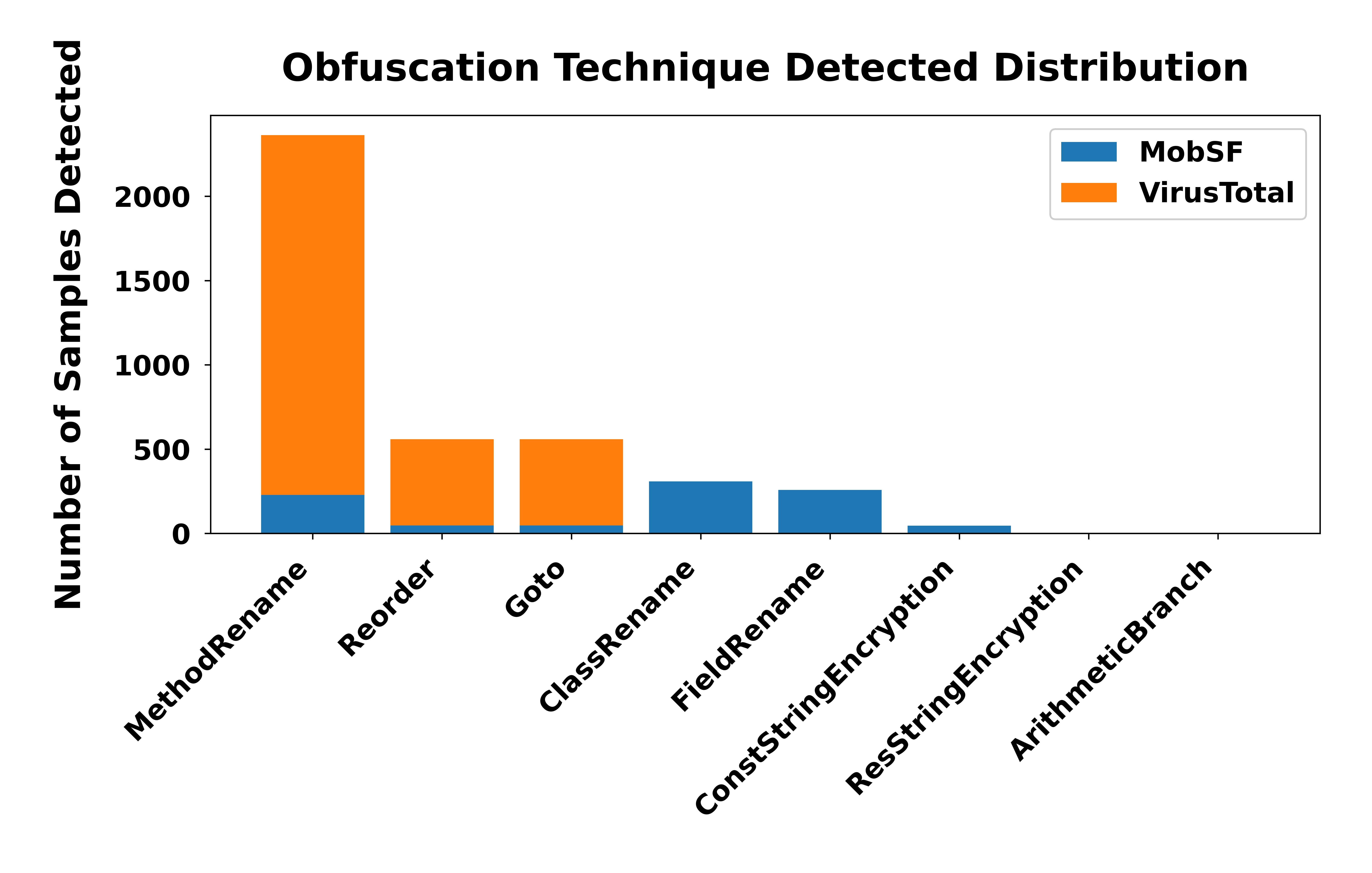}
        \caption{Obfuscation Technique Detection}
        \label{fig:obfuscation_technique_detected}
    \end{subfigure}

    \vspace{0.6em}

    \begin{subfigure}[t]{0.95\linewidth}
        \centering
        \includegraphics[width=\linewidth]{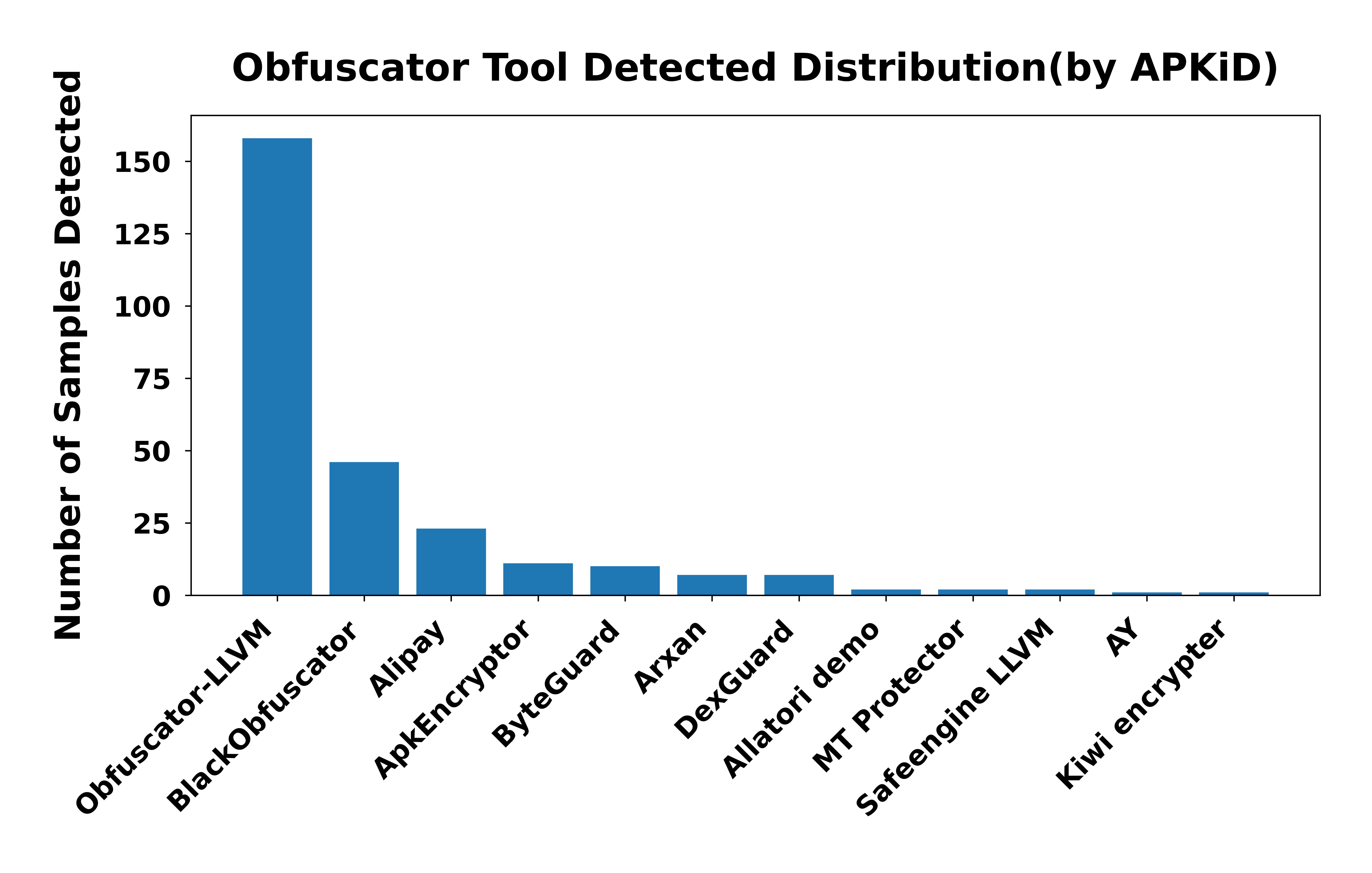}
        \caption{Obfuscator Tool Identification}
        \label{fig:obfuscation_tool_detected}
    \end{subfigure}

    \vspace{0.6em}

    \begin{subfigure}[t]{0.95\linewidth}
        \centering
        \includegraphics[width=\linewidth]{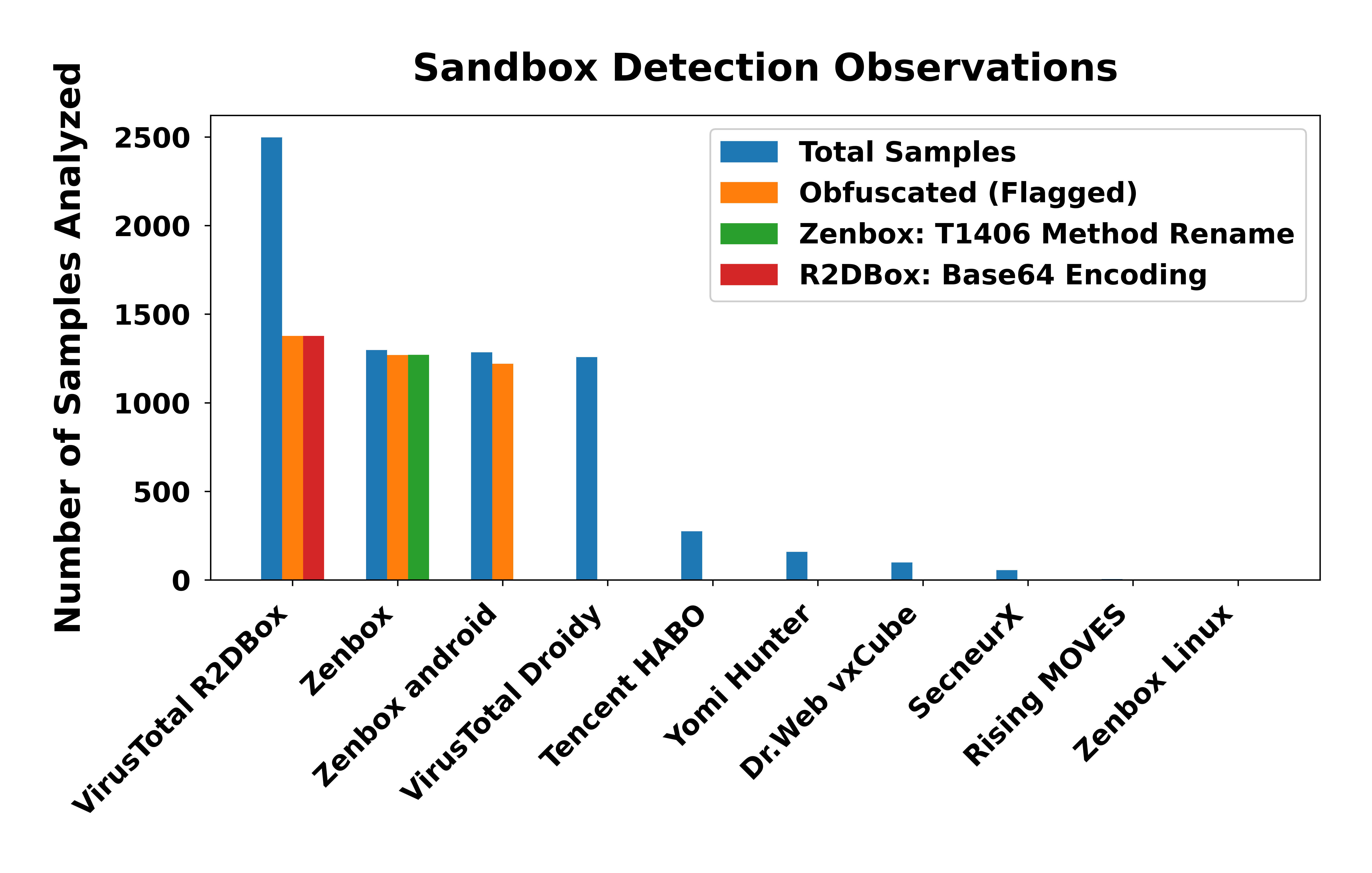}
        \caption{Sandbox Detection Observation}
        \label{fig:sandbox}
    \end{subfigure}

    \caption{Obfuscation Verification Results}
\end{figure}

Our analysis suggests VirusTotal’s \texttt{obfuscated} tag is produced only by the Zenbox and R2DBox sandboxes, and each uses different indicators. In Zenbox, nearly all analyzed samples showed \textit{MITRE T1406}, but the obfuscated tag was applied only when the report specifically said “Obfuscates method names,” implying finer-grained criteria; this also aligns with VirusTotal documentation that states only some sandboxes support MITRE signatures. In R2DBox, every tagged sample showed base64 encoding behavior, suggesting it may be a required condition—though other sandboxes can detect base64 without assigning the \texttt{obfuscated} tag. We also observed \textit{reflection} appears as a separate behavior tag and isn’t automatically tied to obfuscation. Finally, VirusTotal notes obfuscation labeling uses complex, non-public logic across many signals, so our results reflect correlations in behavior reports, not definitive proof of their internal verification method. Our sandbox-related observations are illustrated in Fig.~\ref{fig:sandbox}.

\subsection{Answering the Research Questions}

\textbf{RQ1:} ANDROVEIL constructs a reproducible obfuscated Android malware dataset by combining timestamped malware collection, malware-family labeling, functional verification, and dual-source obfuscation metadata generation. Timestamps are derived from available collection and first-submission metadata, malware family labels are produced using Euphony and AVClass, and all retained APKs are filtered through installation and Monkey-based execution testing. For obfuscation labels, the generation pipeline provides controlled labels for Obfuscapk-transformed samples, while the verification pipeline provides evidence-based labels for originally obfuscated samples.

\textbf{RQ2:} Our results show that obfuscation in originally obfuscated malware can be cross-validated using complementary static and behavioral evidence. MobSF and APKiD reports are useful for identifying obfuscator tools and static obfuscation patterns, while VirusTotal sandbox behavior reports provide behavioral indicators associated with obfuscation-related execution patterns. However, these labels should be interpreted as evidence-based presence indicators rather than exhaustive ground truth, because different obfuscators may implement the same high-level technique differently and some sandbox-level labeling logic is not fully public.

\section{Ethics and Open Science Statement}
Our research adheres to established ethical guidelines for malware research. All samples used in our dataset are sourced exclusively from publicly accessible malware research platforms (AndroZoo and MalwareBazaar), without involving private or sensitive data. All malware analysis is conducted within isolated, controlled environments to prevent accidental distribution or execution of malicious code. The dataset is solely for defensive security research, and appropriate usage guidelines will accompany its release. To foster transparency, reproducibility, and further research, all code and datasets associated with this work are released as open source and permanently archived on Zenodo (DOI: \url{https://doi.org/10.5281/zenodo.20726647}).

\section{Limitations}
The first limitation concerns the representativeness of the generated subset. All synthetically obfuscated samples in the current version of ANDROVEIL are produced using Obfuscapk. Therefore, this subset should not be interpreted as a complete simulation of real-world Android malware obfuscation, where compiler-level, commercial, and custom obfuscators may also be used. Instead, the generated subset is intended to provide controlled and reproducible transformations with known technique labels. The originally obfuscated subset partially addresses this limitation by capturing in-the-wild obfuscation evidence, including obfuscator tools detected through APKiD and MobSF reports. Future versions of ANDROVEIL will incorporate additional obfuscation tools where feasible and generate multiple variants per original sample to better cover technique-level diversity.

The second limitation concerns temporal balance. Although ANDROVEIL extends existing obfuscated Android malware datasets by covering samples from 2021 to 2025, the number of retained samples is higher in earlier years than in more recent years. This imbalance is caused by both the reduced availability of recent AndroZoo samples satisfying our malware filtering threshold and the higher obfuscation failure rate observed for recent MalwareBazaar samples. As a result, the dataset should be described as recent and time-stamped, rather than temporally uniform.

The third limitation concerns the scope of rule-based verification. Our detection framework is based on patterns observed through empirical analysis of MobSF static analysis reports, VirusTotal sandbox behavior reports, and APKiD signatures. As such, the obfuscation labels for originally obfuscated samples represent evidence-based presence indicators rather than exhaustive ground truth. Different obfuscation tools may implement the same high-level technique using different code patterns, and VirusTotal's internal sandbox labeling logic is not fully public. Consequently, absence of a detected label should not be interpreted as proof that a technique is absent.

Finally, Obfuscapk itself has varying success rates across applications. Complex applications, unusual packaging structures, and incompatible SDK or build configurations may cause obfuscation or rebuilding failures. Although our pipeline uses pre-screening, fallback strategies, and post-obfuscation functional verification, some samples cannot be transformed or retained. We include these outcomes in the metadata to support transparency and reproducibility.

\section{Conclusion and Future Work}

In this paper, we presented ANDROVEIL, a reproducible and time-stamped dataset of 9,891 obfuscated Android malware samples spanning 2021 to 2025. ANDROVEIL is constructed through a dual-pipeline methodology: 6,705 originally non-obfuscated samples are transformed and functionally verified through an Obfuscapk-based generation pipeline, while 3,186 originally obfuscated samples are analyzed through a rule-based verification pipeline using MobSF static analysis, APKiD signatures, and VirusTotal sandbox behavior reports. The dataset provides metadata on timestamps, malware family labels, applied or detected obfuscation techniques, detected obfuscator tools, behavioral indicators, and functional verification status.

A key design choice in ANDROVEIL is that it preserves the distinction between controlled generated obfuscation and originally observed in-the-wild obfuscation. The generated subset supports reproducible robustness benchmarking under known transformations, while the originally obfuscated subset provides evidence for real-world obfuscation practices. This makes ANDROVEIL suitable for multiple downstream tasks, including obfuscated malware detection, robustness evaluation, malware family analysis, and reproducible metadata generation for future Android malware datasets.

Future work will expand the collection of recent samples to improve temporal coverage, incorporate additional obfuscation tools beyond Obfuscapk, generate multiple obfuscated variants per original sample, and further validate rule-based obfuscation labels using controlled samples and expert-reviewed subsets. We also plan to explore AI-assisted methods for scalable obfuscation identification and metadata validation.

Future work may expand data collection of recent samples for stronger temporal coverage, incorporate additional obfuscation tools, and leverage AI-assisted approaches for automated obfuscation identification and metadata validation at scale.

\section*{Acknowledgment}
The authors would like to thank Mastercard Canada for supporting this research. The authors also gratefully acknowledge Dr. Logan Schmidt for his careful review and insightful comments, which helped strengthen the research.
\bibliographystyle{ieeetr}
\bibliography{references}

@article{chandran2025static,
  author       = {Saranya Chandran and Sreelakshmi R. Syam and Sriram Sankaran and Tulika Pandey and Krishnashree Achuthan},
  title        = {From Static to AI-Driven Detection: A Comprehensive Review of Obfuscated Malware Techniques},
  journal      = {IEEE Access},
  volume       = {13},
  year         = {2025},
  publisher    = {IEEE},
  pages        = {74335-74358},
}

@inproceedings{arp2014drebin,
  author       = {Daniel Arp and Michael Spreitzenbarth and Malte H{\"u}bner and Hugo Gascon and Konrad Rieck},
  title        = {Drebin: Effective and Explainable Detection of Android Malware in Your Pocket},
  booktitle    = {Proceedings of the Network and Distributed System Security Symposium (NDSS) 2014},
  year         = {2014},
  pages        = {23--26},
  address      = {San Diego, CA, USA},
  publisher    = {Internet Society}
}

@inproceedings{wei2017deep,
  author       = {Fengguo Wei and Yuping Li and Sankardas Roy and Xinming Ou and Wu Zhou},
  title        = {Deep Ground Truth Analysis of Current Android Malware},
  booktitle    = {Proceedings of the International Conference on Detection of Intrusions and Malware, and Vulnerability Assessment (DIMVA)},
  year         = {2017},
  pages        = {252--276},
  address      = {Bonn, Germany},
  publisher    = {Springer}
}

@inproceedings{zhou2012dissecting,
  author       = {Yajin Zhou and Xuxian Jiang},
  title        = {Dissecting Android Malware: Characterization and Evolution},
  booktitle    = {Proceedings of the 2012 IEEE Symposium on Security and Privacy (S\&P)},
  year         = {2012},
  pages        = {95--109},
  address      = {San Francisco, CA, USA},
  publisher    = {IEEE}
}

@inproceedings{kumar2022androobfs,
  author       = {Saurabh Kumar and Debadatta Mishra and Biswabandan Panda and Sandeep Kumar Shukla},
  title        = {AndroOBFS: Time-Tagged Obfuscated Android Malware Dataset with Family Information},
  booktitle    = {Proceedings of the 19th International Conference on Mining Software Repositories (MSR)},
  year         = {2022},
  pages        = {454--458},
  address      = {Pittsburgh, PA, USA},
  publisher    = {IEEE},
  doi          = {10.1145/3524842.3528498}
}

@inproceedings{monika2023analysing,
  author       = {Monika and Yogesh K. Sharma and Deepak S. Tomar and R. K. Pateriya},
  title        = {Analysing Mobile Forensic Datasets: A Systematic Review on Availability, Efficacy, and Limitations},
  booktitle    = {ITM Web of Conferences},
  volume       = {54},
  pages        = {03002},
  year         = {2023},
  publisher    = {EDP Sciences},
  address      = {},
  doi          = {10.1051/itmconf/20235403002}
}

@inproceedings{dong2018understanding,
  author       = {Shuaike Dong and Menghao Li and Wenrui Diao and Xiangyu Liu and Jian Liu and Zhou Li and Fenghao Xu and Kai Chen and Xiaofeng Wang and Kehuan Zhang},
  title        = {Understanding Android Obfuscation Techniques: A Large-Scale Investigation in the Wild},
  booktitle    = {Proceedings of the International Conference on Security and Privacy in Communication Systems (SecureComm)},
  year         = {2018},
  pages        = {172--192},
  publisher    = {Springer},
  address      = {Singapore},
}

@article{you2021comparative,
  author       = {Geunha You and Gyoosik Kim and Seong-je Cho and Hyoil Han},
  title        = {A Comparative Study on Optimization, Obfuscation, and Deobfuscation Tools in Android},
  journal      = {Journal of Internet Services and Information Security (JISIS)},
  volume       = {11},
  number       = {1},
  pages        = {2--15},
  year         = {2021},
  publisher    = {Innovative Information Science & Technology Research Group (ISYOU)},
}

@inproceedings{guo2022survey,
  author       = {Runsheng Guo and Qichao Liu and Man Zhang and Ning Hu and Hui Lu},
  title        = {A Survey of Obfuscation and Deobfuscation Techniques in Android Code Protection},
  booktitle    = {Proceedings of the 2022 IEEE International Conference on Data Science in Cyberspace (DSC)},
  pages        = {40--47},
  year         = {2022},
  publisher    = {IEEE},
  address      = {Guilin, China},
}

@article{sharma2025mosdroid,
  author       = {Yogesh Kumar Sharma and Deepak Singh Tomar and R. K. Pateriya and Shweta Bhandari},
  title        = {MOSDroid: Obfuscation-Resilient Android Malware Detection Using Multisets of Encoded Opcode Sequences},
  journal      = {Computers \& Security},
  volume       = {152},
  pages        = {104379},
  year         = {2025},
  publisher    = {Elsevier},
}

@article{preda2017testing,
  author       = {Mila Dalla Preda and Federico Maggi},
  title        = {Testing Android Malware Detectors Against Code Obfuscation: A Systematization of Knowledge and Unified Methodology},
  journal      = {Journal of Computer Virology and Hacking Techniques},
  volume       = {13},
  pages        = {209--232},
  year         = {2017},
  publisher    = {Springer},
}

@inproceedings{millar2020dandroid,
  author       = {Stuart Millar and Niall McLaughlin and Jesus Martinez del Rincon and Paul Miller and Ziming Zhao},
  title        = {DANdroid: A Multi-View Discriminative Adversarial Network for Obfuscated Android Malware Detection},
  booktitle    = {Proceedings of the Tenth ACM Conference on Data and Application Security and Privacy (CODASPY)},
  pages        = {353--364},
  year         = {2020},
  address      = {New Orleans, LA, USA},
  publisher    = {ACM}
}

@article{tang2022android,
  author       = {Junwei Tang and Ruixuan Li and Yu Jiang and Xiwu Gu and Yuhua Li},
  title        = {Android Malware Obfuscation Variants Detection Method Based on Multi-Granularity Opcode Features},
  journal      = {Future Generation Computer Systems},
  volume       = {129},
  pages        = {141--151},
  year         = {2022},
  publisher    = {Elsevier},
}

@article{aonzo2020obfuscapk,
  title={Obfuscapk: An open-source black-box obfuscation tool for Android apps},
  author={Aonzo, Simone and Georgiu, Gabriel Claudiu and Verderame, Luca and Merlo, Alessio},
  journal={SoftwareX},
  volume={11},
  pages={100403},
  year={2020},
  publisher={Elsevier}
}

@misc{virustotal,
  author       = {VirusTotal},
  title        = {VirusTotal},
  year         = {2026},
  howpublished = {\url{https://www.virustotal.com/}},
  note         = {Accessed: 2026-03-10}
}

@inproceedings{Allix:2016:ACM:2901739.2903508,
    author = {Allix, Kevin and Bissyand{\'e}, Tegawend{\'e} F. and Klein, Jacques and Le Traon, Yves},
    title = {AndroZoo: Collecting Millions of Android Apps for the Research Community},
    booktitle = {Proceedings of the 13th International Conference on Mining Software Repositories},
    series = {MSR '16},
    year = {2016},
    isbn = {978-1-4503-4186-8},
    location = {Austin, Texas},
    pages = {468--471},
    numpages = {4},
    url = {http://doi.acm.org/10.1145/2901739.2903508},
    doi = {10.1145/2901739.2903508},
    acmid = {2903508},
    publisher = {ACM},
    address = {New York, NY, USA},
}

@misc{bazaarabusech2025,
  author       = {abuse.ch and Spamhaus},
  title        = {MalwareBazaar},
  year         = {2026},
  howpublished = {\url{https://bazaar.abuse.ch/}},
  note         = {Accessed: 2026-04-22}
}

@misc{euphony,
  author       = {fmind},
  title        = {Euphony},
  year         = {2026},
  howpublished = {\url{https://github.com/fmind/euphony}},
  note         = {Accessed: 2026-04-22}
}

@misc{avclass,
  author       = {MaliciaLab},
  title        = {AVClass},
  year         = {2026},
  howpublished = {\url{https://github.com/malicialab/avclass}},
  note         = {Accessed: 2026-04-22}
}

@misc{apkid,
  author       = {rednaga},
  title        = {APKiD},
  year         = {2026},
  howpublished = {\url{https://github.com/rednaga/APKiD}},
  note         = {Accessed: 2026-03-10}
}

@misc{mobsf,
  author       = {{MobSF Project}},
  title        = {Mobile Security Framework (MobSF)},
  year         = {2026},
  howpublished = {\url{https://github.com/MobSF/Mobile-Security-Framework-MobSF}},
  note         = {Accessed: 2026-03-05}
}

@misc{obfuscapk,
  author       = {Claudiu Georgiu},
  title        = {Obfuscapk},
  year         = {2026},
  howpublished = {\url{https://github.com/ClaudiuGeorgiu/Obfuscapk}},
  note         = {Accessed: 2026-04-22}
}

@misc{dexprotector,
  author       = {{Licel Corporation}},
  title        = {DexProtector},
  year         = {2026},
  howpublished = {\url{https://github.com/dexprotector}},
  note         = {Accessed: 2026-04-22}
}

@misc{r8,  author       = {Google},  title        = {R8},  year         = {2026},  howpublished = {\url{https://r8.googlesource.com/r8}},  note         = {Accessed: 2026-04-22}}

@misc{redex,
  author       = {Facebook},
  title        = {ReDex},
   year         = {2026},
  howpublished = {\url{https://github.com/facebook/redex}},
 note         = {Accessed: 2026-04-22}
 
}

@misc{deguard,
  author       = {{ETH Zürich}},
  title        = {DeGuard},
  year         = {2026},
  howpublished = {\url{http://apk-deguard.com/}},
  note         = {Accessed: 2026-04-22}
}

@INPROCEEDINGS{ieeespro2015-JunodRWM,
  author={Pascal Junod and Julien Rinaldini and Johan Wehrli and Julie Michielin},
  booktitle={Proceedings of the {IEEE/ACM} 1st International Workshop on Software Protection, {SPRO'15}, Firenze, Italy, May 19th, 2015},
  editor = {Brecht Wyseur},
  publisher = {IEEE},
  title={Obfuscator-{LLVM} -- Software Protection for the Masses},
  year={2015},
  pages={3--9},
  doi={10.1109/SPRO.2015.10},
}

@online{blackobfuscator2025,
  author       = {{CodingGay}},
  title        = {BlackObfuscator},
  url          = {https://github.com/CodingGay/BlackObfuscator},
  urldate      = {2025-10-09},
  year         = {2025}
}

@misc{dexguard,
  author       = {Guardsquare},
  title        = {DexGuard},
  year         = {2026},
  howpublished = {\url{https://www.guardsquare.com/dexguard}},
  note         = {Accessed: 2026-04-22}
}

@misc{arxan2025,
  author       = {{Digital.ai}},
  title        = {Arxan},
  year         = {2026},
  howpublished = {\url{https://digital.ai/resource-center/solution-briefs/application-protection-for-android/}},
  note         = {Accessed: 2026-04-22}
}

@online{monkey,
  author       = {Monkey},
  title        = {UI/Application Exerciser Monkey},
  url          = {https://developer.android.com/studio/test/other-testing-tools/monkey},
  urldate      = {2026-04-22},
  year         = {2026}
}

@misc{kaspersky,
  author       = {Kaspersky},
  title        = {IT Threat Evolution in Q2 2025: Mobile Statistics},
  year         = {2025},
  howpublished = {\url{https://securelist.com/malware-report-q2-2025-mobile-statistics/117349/}},
  note         = {Accessed: 2026-04-22}
}

@article{sharma2025characterization,
  title={Characterization of Android Malwares and their families},
  author={Sharma, Tejpal and Rattan, Dhavleesh},
  journal={ACM Computing Surveys},
  volume={57},
  number={5},
  pages={1--31},
  year={2025},
  publisher={ACM New York, NY}
}

@inproceedings{tanha2026selfsupervised,
  author    = {Annan Fu and Hao Pei and Maryam Tanha},
  title     = {Self-Supervised Learning for Android Malware Detection on a Time-Stamped Dataset},
  booktitle = {Proc. IEEE International Conference on Communications (ICC)},
  year      = {2026},
  note       = {Accepted for publication}
}

\end{document}